\documentclass[iicol, pdflatex,sn-mathphys-num]{sn-jnl}% Math and Physical Sciences Numbered Reference Style
\usepackage{placeins}
\usepackage{graphicx}%
\usepackage{multirow}%
\usepackage{amsmath,amssymb,amsfonts, mathtools}%
\usepackage{amsthm}%
\usepackage{mathrsfs}%
\usepackage[title]{appendix}%
\usepackage{xcolor}%
\usepackage{textcomp}%
\usepackage{manyfoot}%
\usepackage{booktabs}%
\usepackage{algorithm}%
\usepackage{algorithmicx}%
\usepackage{algpseudocode}%
\usepackage{listings}%
\theoremstyle{thmstyleone}%
\theoremstyle{thmstyletwo}%

\theoremstyle{thmstylethree}%

\begin{document}

\title[Slowly rotating AdS neutron stars]{Slowly rotating anti--de Sitter neutron stars in the theory of gravity with nonminimal derivative coupling}


\author*[1]{\fnm{Arthur M.} \sur{Akhmedov}}\email{art.akhmedov2013@yandex.ru}

\author*[1]{\fnm{Sergey V.} \sur{Sushkov}}\email{sergey\_sushkov@mail.ru}
%%\equalcont{These authors contributed equally to this work.}

\affil*[1]{\orgdiv{Institute of Physics}, \orgname{Kazan Federal University}, \orgaddress{\street{ Kremliovskaya 16a}, \city{Kazan}, \postcode{420008}, \country{Russia}}}

\abstract{\textbf{Purpose:} We investigate a model of slowly rotating neutron stars within a specific subclass of Horndeski theory featuring nonminimal derivative coupling between a scalar field and the Einstein tensor in the presence of a cosmological constant.
	\textbf{Methods:} Structural and field equations are analyzed using the slow-rotation formalism expanded to the first order in the dimensionless angular velocity. To describe realistic cold nuclear matter, the interior integration scheme is supplemented by modern equations of state (BSk21, BSk26, and FSU2H) parameterized via the piecewise-polytropic method.
	\textbf{Results:} We find a fundamentally new asymptotic behavior of the stellar angular velocity at large distances, which deviates from classical General Relativity due to cosmological constant effects. Numerical integration of the interior configurations yields updated profiles for metric functions, density, total angular momentum, and the moment of inertia under varying nonminimal coupling parameters.
	\textbf{Conclusion:} For XMMU J173203.3$-$344518, $\ell=20\,\mathrm{km}$ is the only sampled value compatible with the inferred radius at the central mass estimate for all three equations of state. At this coupling length, the mass--radius curves still differ substantially from those in general relativity, motivating an examination of the limit $\ell\to\infty$ at fixed equation of state.}

\keywords{Modified gravity, Rotating neutron stars, Equation of state, Cosmological constant}



\maketitle

\section{Introduction}\label{sec1}

	General Relativity (GR) has successfully passed all experimental tests describing gravitational effects on Solar-System scales, that is, in the weak-field regime. However, in recent decades many observational phenomena have emerged that motivate going beyond the domain of applicability of GR (for detailed discussions of these issues, see the review papers \cite{berti2015testing}, \cite{mandal2025modified}).
\par 
A large number of modified-gravity theories are currently known (see \cite{capozziello2011extended, clifton2012modified, nojiri2017modified} and references therein). One such framework, Horndeski theory \cite{horndeski1974second}, is actively developing today and represents the most general scalar--tensor theory of gravity that yields second-order field equations. Due to its generality, this theory includes such models as $f(R)$ gravity, Brans--Dicke theory, Einstein--Gauss--Bonnet gravity, and others (cosmological and astrophysical applications can be found in \cite{kobayashi2019horndeski}).
\par 
An interesting subclass is the so-called theory with nonminimal derivative coupling between a scalar field and the Einstein tensor. The action of this theory is
\begin{equation}
	\begin{multlined}
		S = \int d^4x \sqrt{-g} \left[ \frac{1}{2k}(R-2\Lambda_0) \right. \\ 
		\left. - \frac{1}{2} \left(\alpha g_{\mu\nu} + \beta G_{\mu\nu}\right)\nabla^\mu \phi \nabla^\nu \phi \right] + S^{(m)},
	\end{multlined}
	\label{eq_1}
\end{equation}
where $R$ and $G_{\mu\nu}$ are the Ricci scalar and Einstein tensor, $\kappa = 8\pi G/c^4$, $S^{(m)}$ is the matter action, $\alpha, \beta$ are real theory parameters (the term containing $\alpha$ describes the standard kinetic term of the scalar field, whereas $\beta$ determines the modified part), and $\Lambda_0$ is an unobservable cosmological constant.
\par 
The theory has interesting cosmological properties \cite{sushkov2009exact, sushkov2012realistic, starobinsky2020anisotropy, sushkov2023cosmological, sushkov2025singular}, admits black-hole solutions \cite{rinaldi2012black, kobayashi2014exact}, wormholes \cite{korolev2014exact}, and neutron stars (NS's) \cite{cisterna2015neutron}. The latter are of special interest because these astrophysical objects are directly observed as pulsars.
\par
A model of a static and slowly rotating NS was constructed by A. Cisterna et al.\cite{cisterna2016slowly} for the particular case $\alpha = \Lambda_0 = 0$. A model in the full version of the theory ($\alpha \neq 0 $) was developed by the S.V. Sushkov group, first for a polytropic equation of state (equation of state, EOS), and later for more realistic models \cite{kashargin2023anti, kashargin2025neutron}.
\par 
In this work we consider a slowly rotating NS model in the context of the full theory. A new result is obtained from analyzing the asymptotic behavior of the angular velocity of a relativistic object in a theory with a cosmological constant. Accounting for rotational effects provides a more complete NS description within the model and enables an additional link to observational data, namely pulsar rotation periods. We show that applicability of the slow-rotation method is supported by a substantial number of observed isolated neutron stars with long rotational periods (relative to so-called millisecond pulsars).

\section{Basic equations}\label{sec2}

 Here, we briefly present the results of a study \cite{kashargin2023anti} that examined the configuration of a non-rotating star.
 
\subsection{Action and field equations}\label{subsec2_1}

	In action (\ref{eq_1}), due to the possibility of redefining the scalar field \ $|\alpha|^{1/2}\phi \rightarrow  \phi$, the parameter $\alpha$ can be rewritten as $\varepsilon_1 = \pm 1$. The parameter $\beta$ has dimensions of length squared, so one has $\beta = \varepsilon_2 \ell^2$, where $\varepsilon_2 = \pm 1$ and $\ell$ is the nonminimal-coupling parameter. Then the action takes the form
	
	\begin{equation}
		\begin{multlined}
			S=\int d^4x \sqrt{-g}\left[\frac{1}{2k}(R-2\Lambda_0) \right. \\ 
			\left. - \frac{1}{2}\left(\varepsilon_1 g_{\mu\nu} + \varepsilon_2 \ell^2 G_{\mu\nu}\right)\nabla^\mu \phi \nabla^\nu \phi \right]
			+ S^{(m)}.
			\label{eq_2}
		\end{multlined}
	\end{equation}
	
	By varying action (\ref{eq_2}) with respect to the metric $g_{\mu\nu}$ and scalar field $\phi$, we obtain the following field equations:
	
	\begin{equation}
		\begin{split}
			\frac{1}{\kappa}\left(G_{\mu\nu} + g_{\mu\nu}\Lambda_{0}\right) = & \ \varepsilon_{1} T_{\mu\nu}^{(\phi)} + T_{\mu\nu}^{(m)} \\
			& + \varepsilon_{2}\,\ell^{2}\Theta_{\mu\nu}, \\
			\nabla_{\mu}J^{\mu} = & \ 0,
		\end{split}
		\label{eq_3}
	\end{equation}

	where the tensors $T_{\mu\nu}^{(\phi)}$ and $\Theta_{\mu\nu}$ are explicitly written out in \cite{kashargin2023anti}, $T_{\mu\nu}^{(m)}$ is the perfect-fluid energy--momentum tensor and 
	\begin{equation}
		J^{\mu} = \left(\varepsilon_{1}g^{\mu\nu} + \varepsilon_{2}\ell^2G^{\mu\nu}\right)\nabla_{\mu}\phi.
		\label{eq_4}
	\end{equation}.

\subsection{Static model}\label{sec2_2}
	
	In the article the authors derived the following system of equations for a static star:
		\begin{align}
		\frac{dB}{dx}
		&= -\frac{1}{\Delta}\Big[
		\big((1-\xi)x^{4}-(1+5\xi)x^{2}+2\big)B \nonumber\\
		&\quad
		+\big((1+x^{2})\mathcal{E}+2(3+x^{2})P\big)x^{2}B \nonumber\\
		&\qquad
		-(1+x^{2})^{2}\big(2+(1-\xi)x^{2}-x^{2}\mathcal{E}\big)
		\Big], 
		\label{eq_5}
		\\[6pt]
		\frac{dP}{dx}
		&= -\frac{(\mathcal{E}+P)(1-B+x^{2})}{2xB},
		\label{eq_6}
		\\[6pt]
		\frac{dA}{dx}
		&= \frac{A(1-B+x^{2})}{xB},
		\label{eq_7}
		\\[6pt]
		\Psi^{2}
		&= \frac{x^{2}(1+\xi-P)}{\varepsilon_{2}\,B(1+x^{2})},
		\label{eq_8}
	\end{align}
	
	\noindent where
	$$
	\Delta = x(1+x^{2})\big(2+(1-\xi)x^{2}+x^{2}P\big)
	$$
	and we introduce the following dimensionless quantities:
	\begin{align*}
		\xi &= \Lambda_{0}\ell^{2}, & x &= \frac{r}{\ell}, & \mathcal{E} &= \kappa \ell^{2}\epsilon, \\
		P &= \kappa \ell^{2}p, & \Psi^{2} &= \kappa \ell^{2}(\phi'(r))^{2}. &&
	\end{align*}

\section{Slow-rotation approximation}\label{sec3}

According to The ATNF (Australia Telescope National Facility) Pulsar Catalogue\footnote{The ATNF Pulsar Catalogue is accessible at
	\url{https://www.atnf.csiro.au/research/pulsar/psrcat/}}, about 88\% of isolated pulsars have periods longer than 30 milliseconds, i.e., they are not millisecond pulsars. For such pulsars, the so-called slow-rotation method proposed in \cite{hartle1967slowly} for rotating NSs in GR is applicable. 
\par
The most general form of an axisymmetric metric is
\begin{equation}
	\begin{multlined}
		ds^{2} = -A\,d(ct)^{2} + \frac{dr^{2}}{B} + r^{2}\left(d\theta^{2} + \right. \\ \left. + \sin^{2}\theta\, \left(d\varphi - \omega dt\right)^{2}\right),
		\label{eq_9}
	\end{multlined}
\end{equation}
where $A$, $B$, $\omega$ are functions of $r$ and $\theta$. The function $\omega$ is the angular velocity of the star at point $\left(r, \theta\right)$. This yields the obvious relation for the angular velocity measured by an infinitely distant observer:
\begin{equation}
	\Omega = \omega|_{r \rightarrow \infty}.
\end{equation}
\par 
To simplify the expansion \cite{kashargin2008slowly}, introduce a small parameter $\alpha = \Omega R / c \ll 1$ (the slow-rotation method requires this parameter to be small).
\par
Following the standard procedure, expand functions A, B, $\omega$, and $\phi$ in this parameter. It is important that the metric functions (and scalar field) contain only even expansion terms, while $\omega$ contains only odd ones (changing the sign of $\omega$ is equivalent to changing the sign of t; in other words, the direction of rotation does not affect the metric form):
\begin{equation}
	\begin{aligned}
		A(r, \theta) &= a_0(r) + \alpha^2a_2(r, \theta) + \mathcal{O}(\alpha^4)
		\\
		B(r, \theta) &= b_0(r) + \alpha^2b_2(r, \theta) + \mathcal{O}(\alpha^4)
		\\
		\phi(r, \theta) &= \phi_0(r) + \alpha^2\phi_2(r, \theta) + \mathcal{O}(\alpha^4)
		\\
		\omega(r, \theta) &= \alpha\omega_1(r, \theta) + \mathcal{O}(\alpha^3),
		\label{eq_10}
	\end{aligned}
\end{equation}
where  $a_0(r)$, $ b_0(r)$, $ \phi_0(r)$ are unperturbed functions satisfying system from \cite{kashargin2023anti}.
\par
In addition, define the 4-velocity vector as follows:
\begin{equation}
	\textbf{u} = \left\{u_t,\hspace{0.1cm} 0,\hspace{0.1cm} 0,\hspace{0.1cm} \omega u_t\right\}.
	\label{eq_11}
\end{equation}
\par
We consider the expansion up to order $\alpha$. In this case, changes in central energy density and pressure due to rotational deformations can be neglected \cite{hartle1967slowly}. Moreover, the metric functions contain only the unperturbed part. Upon substituting (\ref{eq_9}) with (\ref{eq_10}) into equations (\ref{eq_3}) -- (\ref{eq_4}), as expected, we recover unperturbated equations and an additional equation for function $\omega$ (the solution of this cumbersome equation is given in the Appendix).
\section{Exterior solution}\label{sec4}
	
	Consider the behavior of equations (\ref{eq_5}) -- (\ref{eq_8}) outside the star ($r \geqslant R$), where $p(r) = 0$,  $\epsilon(r) = 0$:
	the metric functions represent the anti--de Sitter--Schwarzschild black-hole solution:
	\begin{equation}
	\begin{split}
		A(r) = B(r) &= 1 - \frac{r_g}{r} + \frac{|\Lambda_{AdS}|}{3}r^2, \hspace{0.2cm} \\ \Psi^2(r) &= 0.
		\label{eq_AdS}
	\end{split}
	\end{equation}

	where $r_g = \frac{2GM}{c^2}$, $\Lambda = \Lambda_{AdS} = - 1/\ell^2$ is the effective negative cosmological constant.
	Knowing the metric functions outside the star, consider asymptotic behavior of (\ref{eq_a3}) taking (\ref{eq_AdS}) into account:
	\begin{equation}
		\omega'' + \frac{4}{r}\omega' - \frac{8\Lambda}{\Lambda r^2 + 1 - r_g/r}\omega = 0. 
		\label{eq_12}
	\end{equation} 
	\par 
	As r tends to infinity, one must compare $\Lambda r^2$ with unity. Assume $\Lambda r^2 \ll 1$ and $\chi = \sqrt{8\Lambda}$, then solution (\ref{eq_12}) has the form:
	\begin{equation}
		\omega(r)= 
		C_1 \left(\chi r - 1\right)\frac{{e}^{\chi r} }{r^{3}}+C_2 \left(\chi r + 1\right)\frac{{e}^{-\chi r} }{r^{3}}.
		\label{eq_13}
	\end{equation}
	\par
	A large amount of observational data indicates that the cosmological constant is small \cite{Riess1998, Perlmutter1999, Planck2018Parameters}. Therefore, we may expand solution (\ref{eq_13}) in powers of $\chi$ as a small parameter:
	\begin{equation}
		\begin{aligned}
			\omega(r) & = \frac{1}{r^3}\left(C_2 - C_1\right) - \frac{1}{2r}\left(C_2 - C_1\right)\chi^2 \\
			&\quad
			+ \frac{1}{3}\left(C_1 + C_2\right)\chi^3 -
			- \frac{1}{8}r\left(C_2 - C_1\right)\chi^4 \\
			&\quad
			+ \frac{1}{30}r^2\left(C_1 + C_2\right)\chi^5 + ... \hspace{0.2cm}. \nonumber
		\end{aligned}
	\end{equation} 
	Redefining:
	\begin{align}
		D_1  & = \frac{1}{3}\left(C_1 + C_2\right)\chi^{3} \\
		D_2  & = C_2 - C_1,
	\end{align}
	we obtain expansion of the form:
	\begin{equation}
		\begin{multlined}
			\omega(r) = D_1\left(1 + \frac{1}{10}(\chi r)^2 + ...\right) \\
			+ \frac{D_2}{r^3}\left(1 - \frac{1}{2}(\chi r)^2 - \frac{1}{8}(\chi r)^4 + ...\right).
			\label{eq_asympt}
		\end{multlined}
	\end{equation}	
	\par
\begin{figure}[h]
		\centering
		\includegraphics[width=\linewidth]{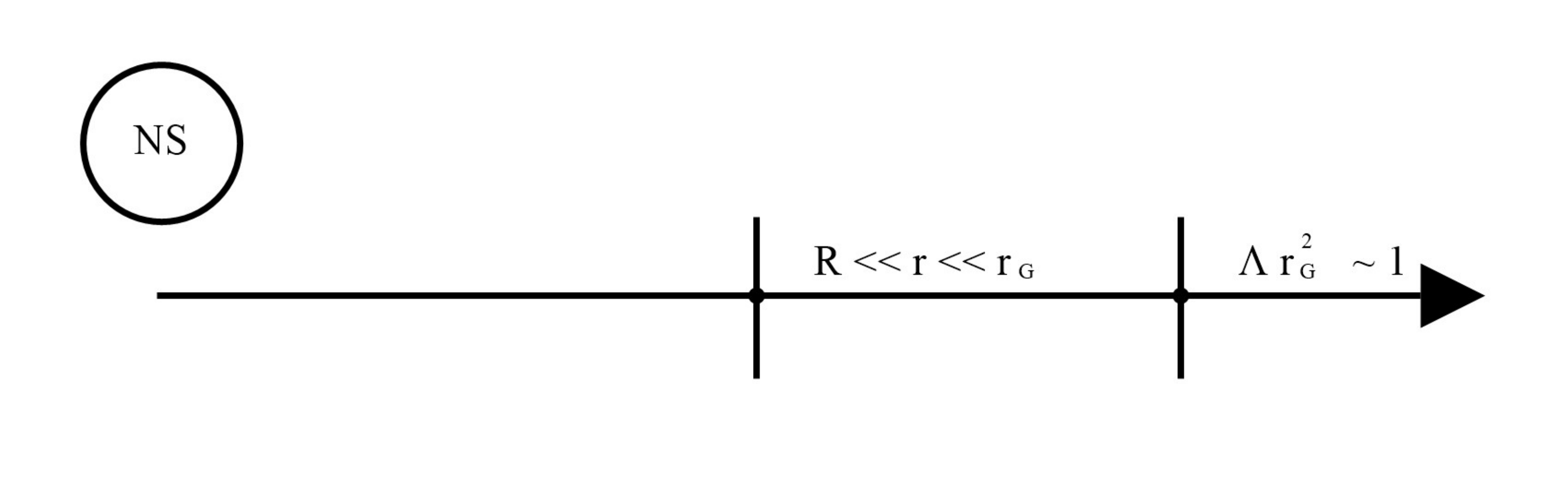}
		\caption{Schematic illustration of the radial scales outside the neutron star.}
		\label{fig:pic}
	\end{figure}

 
	Corrections to the angular velocity become noticeable only at distances comparable to galactic scales, since this is where galactic rotation curves begin to deviate from classical dynamics \cite{sofue2001rotation} (see Fig.\ref{fig:pic}). These deviations can be explained either by dark-matter halos or by modified gravity. In other words, $\Lambda r^2$ becomes comparable to unity only for $r \geqslant r_G$, where $r_G \sim 10$ kpc, and our assumption of small $\Lambda r^2$ is valid:
	\begin{equation}
		\begin{multlined}
			\omega(r) = D_1\left(1 + \mathcal{O}(\Lambda r^2)\right) \\
			+ \frac{D_2}{r^3}\left(1 + \mathcal{O}(\Lambda r^2)\right).
		\end{multlined}
	\end{equation}

	Analyzing the asymptotic behavior of angular velocity far from the neutron star, we assume $ r << r_G $, so the asymptotics takes the classical \cite{hartle1967slowly} form:
	\begin{equation}
		\omega(r) = D_1 + \frac{D_2}{r^3} = \Omega - \frac{2GJ}{c^2r^3}, \hspace{0.5 cm} r \geqslant R,
		\label{eq_14}
	\end{equation}
	where
	\begin{equation}
		J = \frac{c^2 R^4}{6G}\left.\frac{d\omega}{dr}\right|_{r=R}
		\label{eq_15}
	\end{equation}
	is identified with the total angular momentum of the star.
	\par 
	The moment of inertia is defined as:
	\begin{equation}
		I = \frac{J}{\Omega}.
		\label{eq_16}
	\end{equation}
	\par 
	The exterior solution analysis for a nonrotating star is described in detail in \cite{kashargin2023anti}.

\section{Interior solution}\label{sec6}
	
		\subsection{Equation of State: Piecewise-Polytropic Method}
	To solve equations (\ref{eq_5}) -- (\ref{eq_8}) and (\ref{eq_a3}), the system must be supplemented with an equation of state (EOS). Currently, countless EOSs are given in tabulated form. A much more convenient approach is EOS parametrization via piecewise polytropes (PPEOS) \cite{read2009constraints}. In this method, the star is divided into layers with boundaries:
	$$
	\rho_0 < \rho_1 < ... < \rho_c.
	$$
	\par 
	Each layer is characterized by its own polytropic EOS:
	$$
	p(\rho) = K_i\rho^{\Gamma_i}.
	$$
	\par 
	The energy density is defined as:
	\begin{equation}  
		\epsilon(\rho) = (1 + a_i)\rho + \frac{K_i}{\Gamma_i - 1}\rho^{\Gamma_i},
		\label{eq_17}
	\end{equation}
	where
	$$ 
	a_i = \frac{\epsilon(\rho_{i-1})}{\rho_{i-1}} - 1 - \frac{K_i}{\Gamma_i - 1}\rho_{i-1}^{\Gamma_i - 1}.
	$$
	This method allows one to parametrize any EOS and incorporate it into the numerical scheme in the simplest way. We consider EOSs parametrized in \cite{suleiman2022polytropic} with 7 polytropes, namely:
	\begin{itemize}
		\item \textbf{BSk 21} \cite{goriely2010further}: a stiff nonrelativistic unified Skyrme-type density functional with a single description of the NS crust and core;
		\item \textbf{BSk 26} \cite{pearson2018unified}: a softer version of the Skyrme-type functional;
		\item \textbf{FSU2H} \cite{tolos2017equation}: a relativistic EOS obtained by including hyperonic contributions near the NS core.
	\end{itemize}
	\subsection{Numerical Integration Scheme}
	We investigated the interior configuration of a neutron star by numerically integrating the full system (\ref{eq_5}) -- (\ref{eq_8}) and (\ref{eq_a3}) according to the following scheme. First, equations for a nonrotating star were integrated in full accordance with \cite{kashargin2023anti}. This yields pressure $p(r)$ and density $\rho(r)$ profiles inside the star, as well as stellar radius $R$ and mass $M$. Next, equation (\ref{eq_a3}) is solved using known functions $A$, $B$, $\psi$. We also note that the quantity $A''$ appearing in the equation is straightforwardly expressed via the derivative of (\ref{eq_7}). Initial conditions for (\ref{eq_a3}) are set as follows:
	\begin{equation}
		\omega(0) = \omega_c, \hspace{0.2 cm} \omega'(0) = 0,
	\end{equation}
	where $\omega_c$ is an arbitrary (but small) quantity. We use $\omega_c = 1$.
	\par
	Using values $\omega(R)$ and $\omega'(R)$, formulas (\ref{eq_14}) -- (\ref{eq_16}) yield $\Omega$, $J$, and $I$.
	\subsection{Numerical Integration Results}
	As shown in \cite{kashargin2025neutron}, the asymptotic NS mass can become negative for case $-3 < \xi < 1, \hspace{0.1cm} \xi \neq -1$. Since such solutions are physically meaningless, we restrict ourselves to the particular case $\xi = - 1$.
	\par
\begin{figure}[h]
		\centering
		\includegraphics[width=0.45\textwidth]{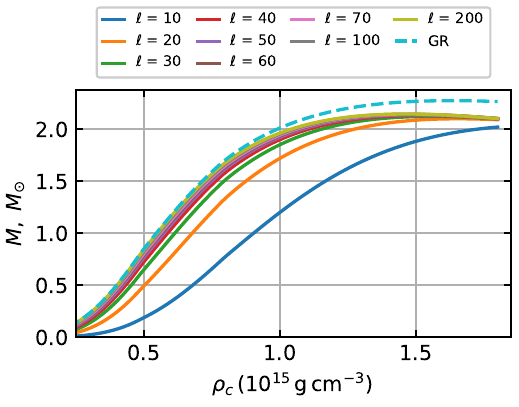}
		\caption{Dependence of maximum NS mass on central density for different values of the nonminimal-coupling parameter, compared with GR (dashed curve). EOS BSk21}
		\label{fig1}
	\end{figure}
\begin{figure}[h]
		\centering
		\includegraphics[width=0.45\textwidth]{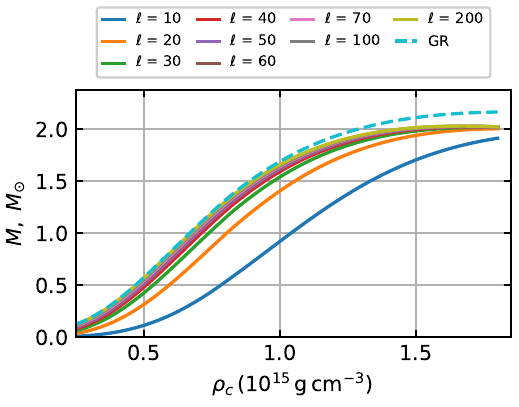}
		\caption{Dependence of maximum NS mass on central density for different values of the nonminimal-coupling parameter, compared with GR (dashed curve). EOS BSk26}
		\label{fig2}
	\end{figure}
\begin{figure}[h]
		\centering
		\includegraphics[width=0.45\textwidth]{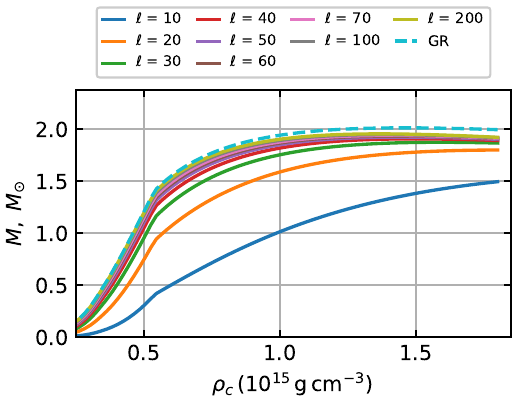}
		\caption{Dependence of maximum NS mass on central density for different values of the nonminimal-coupling parameter, compared with GR (dashed curve). EOS FSU2H}
		\label{fig3}
	\end{figure}

	We numerically integrated system (\ref{eq_5}) -- (\ref{eq_8}) and (\ref{eq_a3}) for different values of the nonminimal-coupling parameter $\ell$ (in kilometers)and for three EOSs.
	On Fig.\ref{fig1}-\ref{fig3}, the dependence of the maximum NS mass on central density is shown. For comparison, we also plot the curve obtained by integrating the classical Tolman--Oppenheimer--Volkoff system. It is seen that GR gives a larger maximum mass at a given density.

	\par
		
\begin{figure}[h]
		\centering
		\includegraphics[width=0.45\textwidth]{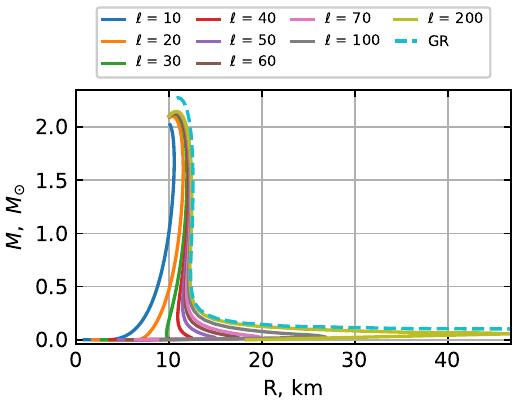}
		\caption{Mass--radius curves for different values of the nonminimal-coupling parameter, compared with GR (dashed curve). EOS BSk21}
		\label{fig4}
	\end{figure}

\begin{figure}[h]
		\centering
		\includegraphics[width=0.45\textwidth]{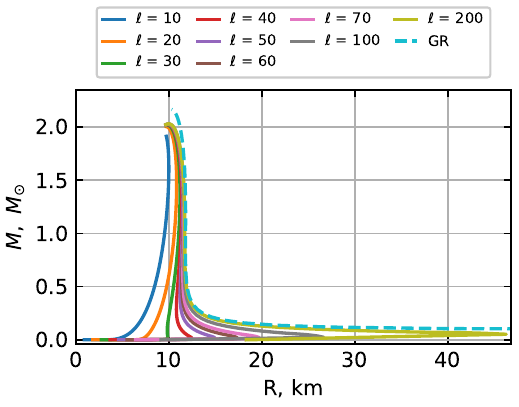}
		\caption{Mass--radius curves for different values of the nonminimal-coupling parameter, compared with GR (dashed curve). EOS BSk26}
		\label{fig5}
	\end{figure}

\begin{figure}[h]
		\centering
		\includegraphics[width=0.45\textwidth]{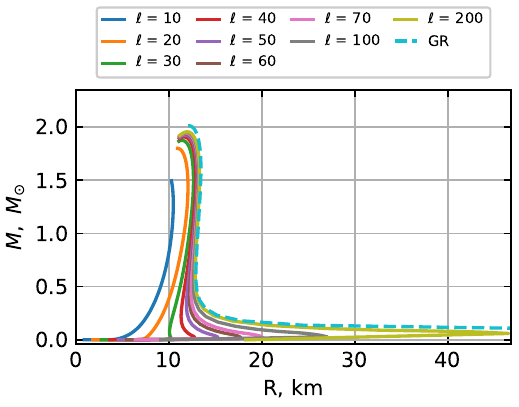}
		\caption{Mass--radius curves for different values of the nonminimal-coupling parameter, compared with GR (dashed curve). EOS FSU2H}
		\label{fig6}
	\end{figure}

	On Fig.\ref{fig4}-\ref{fig6}, the dependence of maximum NS mass on radius (the mass--radius curve) is shown for different values of the nonminimal-coupling parameter and different EOSs. As comparison objects, we use the GR mass--radius curve.
	
	Figures \ref{fig4}-\ref{fig6} shows that the largest mass at a given radius is obtained in GR. Moreover, behavior of curves at small $0 < \ell < 30$ is similar to so-called strange-star curves: with increasing radius, the mass grows rather than decreases. This feature is well described by quark EOSs \cite{haensel2007potekhin}. For $\ell > 30$, a turning point appears in the mass?radius curve. At low central densities, the stellar mass increases with radius. Beyond a certain central density, the trend reverses, and the mass increases as the radius decreases. This behavior may be interpreted as a phase transition in the stellar core driven by the nonminimal coupling parameter rather than by the EOS. At the same time, curves with $\ell > 100$ km tend to the GR case, explained by the presence of a negative cosmological constant \cite{kashargin2023anti}.
	\par
\begin{figure}[h]
		\centering
		\includegraphics[width=0.45\textwidth]{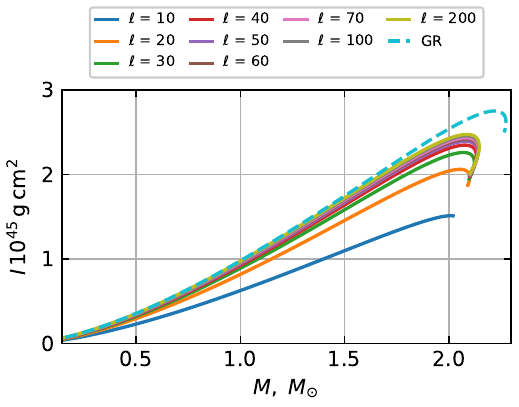}
		\caption{Dependence of NS moment of inertia on its maximum mass for different values of parameter $\ell$, compared with GR (dashed curve). EOS BSk21}
		\label{fig7}
	\end{figure}
\begin{figure}[!htbp]
		\centering
		\includegraphics[width=0.45\textwidth]{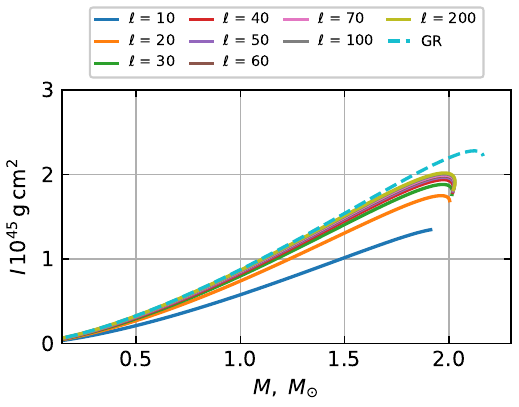}
		\caption{Dependence of NS moment of inertia on its maximum mass for different values of parameter $\ell$, compared with GR (dashed curve). EOS BSk26}
		\label{fig8}
	\end{figure}
\begin{figure}[!htbp]
		\centering
		\includegraphics[width=0.45\textwidth]{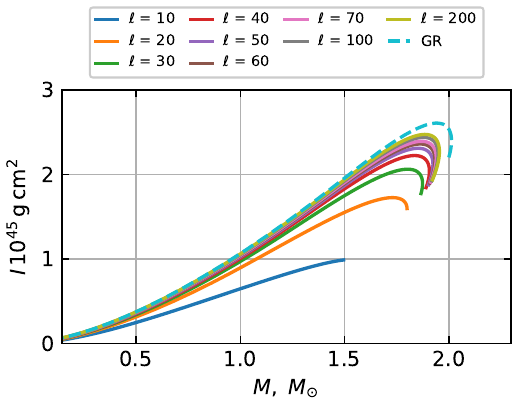}
		\caption{Dependence of NS moment of inertia on its maximum mass for different values of parameter $\ell$, compared with GR (dashed curve). EOS FSU2H}
		\label{fig9}
	\end{figure}

	Figures \ref{fig7}-\ref{fig9} shows the dependence of NS moment of inertia on its maximum mass for different values of the nonminimal-coupling parameter and different EOSs. The cosmological constant affects the maximum NS mass. Therefore, as expected, objects with smaller $I$ at a given mass are obtained, since they are more compact.
	
\FloatBarrier
\section{Conclusion}
	In this work, a model of a slowly rotating neutron star was considered within a Horndeski-gravity subclass: the theory with nonminimal derivative coupling (\ref{eq_2}).
	\par
	The slow-rotation method was implemented by expanding metric functions in powers of the dimensionless parameter $\alpha = \Omega R / c << 1$ (see formulas (\ref{eq_10})) to first order. This accuracy allows one to obtain the angular velocity (\ref{eq_14}), angular momentum (\ref{eq_15}), and moment of inertia (\ref{eq_16}) of the star. Applicability of the method is supported by observed pulsar periods: more than 88\% of isolated neutron stars are not millisecond pulsars .
	\par 
	As equations of state, realistic cold nuclear-matter functionals were used. Parametrization was performed with the piecewise-polytropic method (see formula (\ref{eq_17})), providing the simplest integration of EOSs into the full equation system.
	\par 
	Analysis of the vacuum solution of equations (\ref{eq_5}) -- (\ref{eq_8}) and (\ref{eq_a3}) demonstrates anti--de Sitter--Schwarzschild asymptotics for metric functions. A fundamentally new result was obtained from analyzing the asymptotic behavior of the angular velocity of a relativistic object in a theory with a cosmological constant. The asymptotic behavior of stellar angular velocity at large distances (\ref{eq_asympt}) deviates from the classical form (\ref{eq_14}) and has not previously appeared in the literature. We argue that such corrections make a substantial contribution only at distances comparable to galactic sizes, i.e., tens of kiloparsecs. Therefore, for the NS model we can keep only the first terms of expansion (\ref{eq_asympt}) and work with classical asymptotics.
	\par 
	The numerical solutions yield the mass as a function of central
	density (Figs.~\ref{fig1}--\ref{fig3}), the mass--radius relations
	(Figs.~\ref{fig4}--\ref{fig6}), and the moment of inertia as a
	function of mass (Figs.~\ref{fig7}--\ref{fig9}). At small values
	of $\ell$, the mass--radius curves resemble those of strange
	stars. As $\ell$ increases, the curves approach the corresponding
	general-relativistic results.
	\par
	The compact object XMMU J173203.3$-$344518 in the supernova
	remnant HESS J1731$-$347 has an inferred mass of
	$M=0.77^{+0.20}_{-0.17}\,M_\odot$ and radius of
	$R=10.4^{+0.86}_{-0.78}\,\mathrm{km}$
	\cite{doroshenko2022strangely}. All sampled values of $\ell$
	can reproduce the central mass estimate. At that mass, the
	predicted radius lies within the reported radius interval for
	$\ell=20\,\mathrm{km}$ with BSk21,
	$\ell=20,\,30,\,40\,\mathrm{km}$ with BSk26, and
	$\ell=10,\,20\,\mathrm{km}$ with FSU2H. Thus,
	$\ell=20\,\mathrm{km}$ is the only sampled value that satisfies
	this radius criterion for all three equations of state.
	\par
	The mass--radius curves for $\ell=20\,\mathrm{km}$ still differ
	substantially from their general-relativistic counterparts. The
	equations of state used here describe hadronic matter and do not
	model self-bound strange quark matter. The resemblance of these
	curves to those of strange stars therefore concerns the shape
	of the mass--radius relation. To assess how the nonminimal
	coupling affects this relation, it is important to examine the
	limit $\ell\to\infty$ at fixed equation of state and compare
	the limiting curves with those obtained in general relativity.

%%%%%%%%%%%%%%%%%%%%%%%%%%%%%%%%%%%%%%%%%%%%%%%%%%%%%%%%%% 
\section*{Acknowledgments}
%%%%%%%%%%%%%%%%%%%%%%%%%%%%%%%%%%%%%%%%%%%%%%%%%%%%%%%%%% 
The work is supported by the Russian Science Foundation grant 
No.~25-22-00163. 

\begin{appendices}

\section{Equation for angular velocity}\label{secA1}

Substituting the metric \eqref{eq_9} and the expansion \eqref{eq_10}
into the field equations \eqref{eq_3}, and retaining terms to first
order in rotation, gives
\begin{equation}
	\begin{aligned}
		&D(r)\bigl(\partial_\theta^2\omega
		+3\cot\theta\,\partial_\theta\omega\bigr)\\
		&\quad + A(r)\partial_r^2\omega
		+ B(r)\partial_r\omega + C(r)\omega = 0.
	\end{aligned}
	\label{eq_a1}
\end{equation}
Here $\omega$ denotes the first-order coefficient $\omega_1$, with the
overall slow-rotation factor suppressed. In the coefficient formulas
below, $\alpha$ and $\beta$ denote the couplings in \eqref{eq_1}.
The equation is written in units with $c=1$, and
$\rho(r)=\epsilon(r)/c^2$.

Setting $\omega(r,\theta)=R(r)W(\theta)$ gives the angular equation
\begin{equation}
	\frac{1}{\sin^3\theta}\frac{d}{d\theta}
	\left(\sin^3\theta\,\frac{dW}{d\theta}\right)
	= \lambda W(\theta),
	\label{eq_a2}
\end{equation}
and the radial equation
\begin{equation}
	-\frac{AR''+BR'+CR}{D}=\lambda R.
	\label{eq_a3}
\end{equation}

The common argument $r$ on the right-hand sides is suppressed below,
and primes denote radial derivatives. The coefficients are
\begin{align}
	A(r) &= \frac{r^2 b_0}{2\kappa}
	- \frac{\beta r^2 b_0^2\psi^2}{4},\\
	D(r) &= \frac{1}{2\kappa} + \frac{\beta b_0\psi^2}{4},\\
	B(r) &= \frac{r}{4\kappa}
	\left(r b_0'+8b_0-\frac{r b_0 a_0'}{a_0}\right)
	\notag\\
	&\quad -\frac{\beta r^2 b_0^2\psi\psi'}{2}\notag\\
	&\quad -\frac{\beta r b_0\psi^2}{8}
	\left(3r b_0'+8b_0-\frac{r b_0 a_0'}{a_0}\right),\\
	C(r) &= C_{\mathrm{g}}(r) + C_\beta(r)
	-\frac{\alpha r^2 b_0\psi^2}{2}\notag\\
	&\quad + r^2(\rho+2p),
\end{align}
where
\begin{align}
	C_{\mathrm{g}}(r)
	&= -\frac{\Lambda r^2}{\kappa}
	+\frac{r^2 b_0\bigl((a_0')^2-2a_0a_0''\bigr)}
	{4\kappa a_0^2} \notag\\
	&\quad -\frac{r(rb_0'+2b_0)a_0'}{4\kappa a_0}
	-\frac{r b_0'}{2\kappa},\\
	C_\beta(r)
	&= \frac{\beta b_0\psi}{8a_0^2}
	\Bigl[2r^2 a_0 b_0\psi a_0'' \notag\\
	&\qquad +4r a_0 b_0(ra_0'+2a_0)\psi' \notag\\
	&\qquad +r\psi H(r)\Bigr],\\
	H(r) &= -r b_0(a_0')^2
	+a_0(3r b_0'+2b_0)a_0' \notag\\
	&\quad +6a_0^2 b_0'.
\end{align}

For the rigid-rotation mode, $\lambda=0$. Equation \eqref{eq_a2}
then gives $\sin^3\theta\,dW/d\theta=\mathrm{const.}$ Regularity
at the poles requires this constant to vanish, so $W$ is constant
and can be absorbed into $R$. Hence
\begin{equation}
	\omega=\omega(r).
	\label{eq_a4}
\end{equation}




\end{appendices}

\bibliography{sn-bibliography}% common bib file

@misc{mandal2025modified,
  author		= "Mandal, S. and Shankaranarayanan, S.",
  year			= "2025",
  note                    = "arXiv preprint arXiv:2502.07437"
}

@article{berti2015testing,
  author		= {Berti, E. and Barausse, E. and Cardoso, V. and others},
  journal		= "Class. Quantum Grav.",
  volume		= "32",
  number		= "24",
  pages			= "243001",
  year			= "2015"
}

@article{capozziello2011extended,
  author		= {Capozziello, S. and {De Laurentis}, M.},
  journal		= "Phys. Rep.",
  volume		= "509",
  number		= "4-5",
  pages			= "167--321",
  year			= "2011"
}

@article{clifton2012modified,
  author		= {Clifton, T. and Ferreira, P. G. and Padilla, A. and Skordis, C.},
  journal		= "Phys. Rep.",
  volume		= "513",
  number		= "1-3",
  pages			= "1--189",
  year			= "2012"
}

@article{nojiri2017modified,
  author		= {Nojiri, S. D. and Odintsov, S. D. and Oikonomou, V. K.},
  journal		= "Phys. Rep.",
  volume		= "692",
  pages			= "1--104",
  year			= "2017"
}

@article{horndeski1974second,
  author		= {Horndeski, G. W.},
  journal		= "Int. J. Theor. Phys.",
  volume		= "10",
  number		= "6",
  pages			= "363--384",
  year			= "1974"
}

@article{kobayashi2019horndeski,
  author		= {Kobayashi, T.},
  journal		= "Rep. Prog. Phys.",
  volume		= "82",
  number		= "8",
  pages			= "086901",
  year			= "2019"
}

@article{sushkov2009exact,
  author		= {Sushkov, S. V.},
  journal		= "Phys. Rev. D",
  volume		= "80",
  number		= "10",
  pages			= "103505",
  year			= "2009"
}

@article{sushkov2012realistic,
  author		= {Sushkov, S. V.},
  journal		= "Phys. Rev. D",
  volume		= "85",
  number		= "12",
  pages			= "123520",
  year			= "2012"
}

@article{starobinsky2020anisotropy,
  author		= {Starobinsky, A. A. and Sushkov, S. V. and Volkov, M. S.},
  journal		= "Phys. Rev. D",
  volume		= "101",
  number		= "6",
  pages			= "064039",
  year			= "2020"
}

@article{sushkov2023cosmological,
  author		= {Sushkov, S. V. and Galeev, R.},
  journal		= "Phys. Rev. D",
  volume		= "108",
  number		= "4",
  pages			= "044028",
  year			= "2023"
}

@article{sushkov2025singular,
  author		= {Sushkov, S. V. and Galeev, R. G.},
  journal		= "Phys. Rev. D",
  volume		= "111",
  number		= "8",
  pages			= "083554",
  year			= "2025"
}

@article{rinaldi2012black,
  author		= {Rinaldi, M.},
  journal		= "Phys. Rev. D",
  volume		= "86",
  number		= "8",
  pages			= "084048",
  year			= "2012"
}

@article{kobayashi2014exact,
  author		= {Kobayashi, T. and Tanahashi, N.},
  journal		= "Prog. Theor. Exp. Phys.",
  volume		= "2014",
  number		= "7",
  pages			= "073E02",
  year			= "2014"
}

@article{korolev2014exact,
  author		= {Korolev, R. V. and Sushkov, S. V.},
  journal		= "Phys. Rev. D",
  volume		= "90",
  number		= "12",
  pages			= "124025",
  year			= "2014"
}

@article{cisterna2015neutron,
  author		= {Cisterna, A. and Delsate, T. and Rinaldi, M.},
  journal		= "Phys. Rev. D",
  volume		= "92",
  number		= "4",
  pages			= "044050",
  year			= "2015"
}

@article{cisterna2016slowly,
  author		= {Cisterna, A. and Delsate, T. and Ducobu, L. and Rinaldi, M.},
  journal		= "Phys. Rev. D",
  volume		= "93",
  number		= "8",
  pages			= "084046",
  year			= "2016"
}

@article{kashargin2023anti,
  author		= {Kashargin, P. E. and Sushkov, S. V.},
  journal		= "J. Cosmol. Astropart. Phys.",
  volume		= "2023",
  number		= "01",
  pages			= "005",
  year			= "2023"
}

@article{kashargin2025neutron,
  author		= {Kashargin, P. E. and Lebedev, A. A. and Sushkov, S. V.},
  journal		= "Symmetry",
  volume		= "17",
  number		= "6",
  pages			= "910",
  year			= "2025"
}

@article{hartle1967slowly,
  author		= {Hartle, J. B.},
  journal		= "Astrophys. J.",
  volume		= "150",
  pages			= "1005",
  year			= "1967"
}

@article{kashargin2008slowly,
  author		= {Kashargin, P. E. and Sushkov, S. V.},
  journal		= "Gravit. Cosmol.",
  volume		= "14",
  number		= "1",
  pages			= "80--85",
  year			= "2008"
}

@article{Riess1998,
  author		= {Riess, A. G. and others},
  journal		= "Astron. J.",
  volume		= "116",
  number		= "3",
  pages			= "1009--1038",
  year			= "1998"
}

@article{Perlmutter1999,
  author		= {Perlmutter, S. and others},
  journal		= "Astrophys. J.",
  volume		= "517",
  number		= "2",
  pages			= "565--586",
  year			= "1999"
}

@article{Planck2018Parameters,
  author		= "Aghanim, N. and others",
  journal		= "Astron. Astrophys.",
  volume		= "641",
  pages			= "A6",
  year			= "2020"
}

@article{sofue2001rotation,
  author		= {Sofue, Y. and Rubin, V.},
  journal		= "Annu. Rev. Astron. Astrophys.",
  volume		= "39",
  number		= "1",
  pages			= "137--174",
  year			= "2001"
}

@article{pearson2018unified,
  author		= {Pearson, J. M. and others},
  journal		= "Mon. Not. R. Astron. Soc.",
  volume		= "481",
  number		= "3",
  pages			= "2994--3026",
  year			= "2018"
}

@article{read2009constraints,
  author		= {Read, J. S. and Lackey, B. D. and Owen, B. J. and Friedman, J. L.},
  title			= "Constraints on a phenomenologically parametrized neutron-star equation of state",
  journal		= "Phys. Rev. D",
  volume		= "79",
  number		= "12",
  pages			= "124032",
  year			= "2009"
}

@article{suleiman2022polytropic,
  author		= {Suleiman, L. and others},
  journal		= "Phys. Rev. C",
  volume		= "106",
  number		= "3",
  pages			= "035805",
  year			= "2022"
}

@article{haensel2007potekhin,
  author		= {Haensel, P. and Potekhin, A. Y. and Yakovlev, D. G.},
  journal		= "Neutron stars",
  volume		= "1",
  pages			= "1--450",
  year			= "2007"
}

@article{doroshenko2022strangely,
  author		= {Doroshenko, V. and others},
  journal		= "Nat. Astron.",
  volume		= "6",
  number		= "12",
  pages			= "1444--1451",
  year			= "2022"
}

@article{goriely2010further,
  author		= {Goriely, S. and Chamel, N. and Pearson, J. M.},
  journal		= "Phys. Rev. C",
  volume		= "82",
  number		= "3",
  pages			= "035804",
  year			= "2010"
}

@article{tolos2017equation,
  author		= {Tolos, L. and Centelles, M. and Ramos, A.},
  journal		= "Astrophys. J.",
  volume		= "834",
  number		= "1",
  pages			= "3",
  year			= "2017"
}

\end{document}